\documentclass[12 pt, a4paper]{article}

\usepackage{graphicx} % Required for inserting images
\usepackage[utf8]{inputenc}
\usepackage[T1]{fontenc}
\usepackage{lmodern}
\usepackage{tgtermes}
\usepackage{geometry}
\usepackage{amsmath} 
\usepackage{amsthm}
\usepackage{amssymb}
\usepackage{dsfont}
\usepackage{float}
\usepackage{color}
\usepackage[english]{babel}
\usepackage[ruled,vlined]{algorithm2e}
\usepackage{multirow}
\usepackage{csquotes}
\usepackage{setspace}
\usepackage{longtable}
\usepackage{caption}
\usepackage{subcaption}
\usepackage{tikz}
\usepackage{emptypage}
\usepackage{bm}
\usepackage{hhline}
\usepackage{diagbox}
\usepackage{pdflscape}
\usepackage[colorlinks, citecolor=blue]{hyperref}
\usepackage[authoryear, round]{natbib}

\newtheorem{theorem}{Theorem}

\allowdisplaybreaks
\title{From theoretical to practical identifiability in autoregressive state-space models}%% le titre doit représenter plus précisément le contenu de l'article si possible. 

\author{Julien Gibaud$^*$ and Fr\'ed\'eric Barraquand
 \\ \\
Institute of Mathematics of Bordeaux, University of Bordeaux,\\ CNRS, Bordeaux INP, Talence, France\\}

\date{}

\begin{document}

\maketitle

%\linenumbers %removed for arxiv, to add when somebody reviews the paper. 

\begin{abstract}
    Discrete-time stochastic state-space models are commonly used to represent imperfectly observed dynamics, such as those of population sizes or animal movement trajectories. However, several studies have reported estimation issues when fitting state-space models to simulated or real data, even in the simplest models and for substantial sample sizes. Formal identifiability analyses suggest theoretical identifiability for most parameters instead. In this paper, we investigate this apparent paradox. We focus on univariate and two-dimensional linear autoregressive models of order one, observed with gaussian error. While both models are theoretically identifiable almost everywhere in the parameter space, we show through simulation studies and formal identifiability evaluation that parameter estimation remains impossible at specific points in parameter space under stationary settings, which then generates practical non-identifiability around these points as observed by previous studies. But the situation is less dire than suggested by the stationary regime:  we show that time series including a transient phase help parameter estimation, in particular for these problematic points in parameter space. We motivate these models by a population dynamics case study of counts of two ungulate species in the Central Italian Alps, which include, as do many ecological surveys, a transient phase at the start of the observed dynamics and potential interaction between species. 
\end{abstract}


\noindent  {\small  $^*$ Correspondence to julien.gibaud@math.u-bordeaux.fr}

\thispagestyle{empty}
 
\newpage

\section{Introduction}

%%%%%%% On the use of SSM in ecology
%% a. Define what are state-space models.
State-space models (SSMs) are continuous or discrete in time dynamical systems defined by two processes. The latent state process describes the modification of the states over time while the observation process models how the unobserved, latent states link to the data collected. The use of SSMs is common in many fields, ranging from neuroscience \citep{wong2006modelling,paninski2010new} to aeronautics \citep{moin2017state} to epidemiology \citep{workneh2009quantifying,hooker2011parameterizing} to economics \citep{aoki1991StateSpace, hamilton1994}. 
%% b. They are used in ecology (and micro-biology)
Ecology and close disciplines commonly rely on SSMs to describe population dynamics \citep{ives2008high} or animal movement \citep{jonsen2005robust}, which can vary in complexity. Ecologists often use one-dimensional models \citep{zeng1998complex, dennis2006estimating} to better understand the dynamics of a single species, sometimes as a first step towards more sophisticated stage-specific or multi-species modelling. Vector-valued SSMs have been proposed to model interactions between species \citep{Ives2003estimating}, capture-recapture data \citep{king2012review} or sparse biodiversity data \citep{kindsvater2018overcoming}. A related field, microbiology, frequently uses nonlinear models to estimate interactions between species, for instance in the study of gut microbiota ecosystems \citep{stein2013intestinal}. In a frequentist framework, a classic method to estimate the parameters of SSMs involves the Kalman Filter \citep{kalman1961new} and the Expectation-Maximization \citep[EM;][]{dempster1977maximum} algorithm. This approach is implemented in the \textbf{MARSS} package \citep{holmes2012MARSS} for the R language \citep{R}. While the statistical approach is now mainstream, it is not without challenges: in a recent review, \citet{AugerMethe2021Aguide} examine key aspects of state-space modeling in ecology, and recall that such models must be identifiable---in theory and in practice---to be useful but, unfortunately, that is not always the case. 
% If we write a paper for Biometrics, it could be useful to list a few other uses of SSMs, in diseases modelling, medecine, ... 

%%%%%%% Identifiability in SSM
% a. What is identifiability? Difference between theoretical and practical identifiability
Before diving into identifiability properties of state-space models, let us first define identifiability in our context. We assume that a model with $p$ parameters $\bm{\theta}=(\theta_1,\dots,\theta_p)$ can be represented by a suitable function of parameters $M:\bm{\theta}\rightarrow M(\bm{\theta})$. For instance, a suitable function for stochastic models is the (log-)likelihood while deterministic state-space models can be represented by the transfer function \citep{bellman1970on}. The model is identifiable on an open set $\Omega$, if for all $\bm{\theta}_1$ and $\bm{\theta}_2$ in $\Omega$, $M(\bm{\theta}_1)=M(\bm{\theta}_2)$ implies that $\bm{\theta}_1=\bm{\theta}_2$, i.e., if the function $M$ is injective. 
%However, we need to distinguish theoretical identifiability from practical identifiability. 
% b. How can we investigate theoretical identifiability? Through exhaustive summaries (paper Cole 2010,2016,2020; us 2025) 
Theoretical identifiability can then be investigated using exhaustive summaries \citep{cole2010determining, cole2016parameter, cole2020parameter,  barraquand2025identifiability}. An exhaustive summary $\bm{\kappa}\in\mathbb{R}^n$ is a vector of parameter combinations which fully determines the model, that is, $M(\bm{\theta}_1)=M(\bm{\theta}_2)$ is equivalent to $\bm{\kappa}(\bm{\theta}_1)=\bm{\kappa}(\bm{\theta}_2)$ for all $\bm{\theta}_1$ and $\bm{\theta}_2$ in parameter space. The model is thus identifiable if the exhaustive summary is injective for the parameters \citep[][Theorem 1]{cole2010determining}. \citet{catchpole1997detecting} show that a model is non-identifiable when the model writes in terms of a smaller number of parameters, i.e. $\bm{\kappa}(\bm{\beta})=\bm{\kappa}(\bm{\theta})$ with $\bm{\beta}=(\beta_1,\dots,\beta_q)$ and $q<p$. In that case, the model is said to be parameter redundant. The non-identifiability can be determined through the symbolic differentiation approach which consists in computing the rank $r$ of the derivative matrix $\partial \bm{\kappa}/\partial \bm{\theta}=(\partial \kappa_j/\partial \theta_i)_{ij}\in\mathbb{R}^{p\times n}$. 
%% Transition -> Despite the theoretical identifiability of classic SSM in ecology, several papers (knape 2008, Auger-Methe 2016 and others) observe estimation issues on the simpliest models.
%Despite \citet{barraquand2025identifiability} show that classical models are identifiable, 
In spite of proofs of theoretical identifiability of most ecological SSMs \citep{barraquand2025identifiability}, multiple articles \citep{knape2008estimability, AugerMethe2016state, certain2018how} have reported estimation issues in simulation-based evaluations of practical identifiability, even for the simplest models. % add cole 2016? not simulation. 

%%%%%% Review of estimation issues : Compensation of the variance parameters (knape) and Bad estimation of the auto-correlation parameter (Auger Methe)
% Here, do we need to talk about works on micro-biology for the perturbation of the steady state? 
In the SSM framework, estimation issues can take many forms. For instance, when two variance parameters (of observation and process errors) are present in the model, \citet[][Figure 2]{knape2008estimability} revealed that estimation of the variance parameters is inconsistent due to the negative correlation between the estimators. Indeed, when a variance parameter is over-estimated, the second is under-estimated. Another estimation issue is observed if the dynamics has already reached steady state when the observations begin. In the context of a linear autoregressive model of order one, \citet[][Figure 1]{AugerMethe2016state} show that the distribution of the autoregressive parameter estimator is centered around zero instead of its true value, and has a large standard deviation when the variance parameters are simulated small. This suggests that low variability in the observed trajectories impedes good estimation of parameters, and that more variance or perturbations of the dynamics are needed. In line with this idea, simulations in the field of human microbial dynamics show that perturbations exciting the dynamics help to obtain informative time series data and estimate all the model parameters \citep{cao2017HumanGut}.

%%%%%%% What we plan to do
% a. AR(1) simulation study to illustrate rho=0 and estimation issues
% b. MAR(1) simulation study to illustrate rho=0 and estimation issues
In this paper, we propose to investigate the ``paradox'' between the theory of identifiability and the estimation issues encountered by ecologists and applied statisticians. To do so, we explore two classic SSMs: the linear autoregressive model of order one (AR(1)) and a 2 $\times$ 2 compartments MAR(1) model (also known as VAR(1) for Vector AutoRegressive). As shown by \citet{barraquand2025identifiability}, these two models are identifiable almost everywhere when fully observed. However, through a simulation study, we show several practical estimation issues for different parameter sets. We motivate this simulation-based evaluation by a case study of \citet{colartti2019longterm} on competition between red deer (\textit{Cervus elaphus}) and chamois (\textit{Rupicapra spp.}). Several previous works \citep{bertolino2009foodniche, andreoli2016feeding} indeed suggested potential for competition between red deer and chamois, and these have then been evidenced using population census data by \citet{colartti2019longterm} and ourselves. 

%We need to write a review on the estimation issues for the AR(1) model based on the papers \citet{knape2008estimability} and \citet{AugerMethe2016state}. On simulation study, \citet{knape2008estimability} shows that the variance parameters cannot be distinguishable from one another. 

%% Illustrative case study
%%%%%%% Give a context for the real data

%When two or more species coexist in the same area and share resources, interspecific competition can influence population dynamics. Competition between species can take several forms. Indeed, interference competition involves direct negative interactions that disrupt another species access to resources. Exploitation competition occurs when a species reduces resource availability from another. When two species share the same predator, their population dynamics could be correlated and leads to apparent competition. % not mentioned because this does not change the competition models (well it could but we don't go into these details so at best this is discussion material). 

%%%%% plan
The paper is organized as follows. In section \ref{TheoreticalContext}, we recall important theoretical results for stochastic SSMs identifiability evaluation based on exhaustive summaries. Our motivating case study of ungulate competition follows in Section \ref{CaseStudy}, with AR(1) and MAR(1) models adjusted to this dataset. Section \ref{SectionAR1} and Section \ref{SectionMAR1} then investigate theoretical identifiability using exhaustive summaries and practical identifiability using simulations, for the same models that are being fitted to the data. Section \ref{Discussion} then discusses what we learned about estimation for the case study or similar data designs, as well as more generally.

\section{Identifiability theory for state-space models}\label{TheoreticalContext}

Our objective in this section is to provide a short overview of relevant identifiability results from a theoretical perspective, that will be applied to the models considered later on. 

In this paper, we consider stochastic state-space models (SSMs) in discrete time. Those are defined by a state equation and an observation equation. The state equation is
\begin{equation}
\label{StateEquation}
    \bm{x}_{t+1}=\bm{Ax}_t+\bm{Bu}_t
\end{equation}
and generates a sequence $(\bm{x}_t)$ of the true $N$-dimensional latent states, while the observation equation can be written as
\begin{equation}
\label{ObservationEquation}
    \bm{y}_t=\bm{Cx}_t+\bm{Du}_t
\end{equation}
and leads to the output sequence $(\bm{y}_t)$ of observations. The input sequence $(\bm{u}_t)$ is assumed here to be a white noise process, such that for all $t \geq 0$, $\bm{u}_t\sim \mathcal{N}(\bm{0}, \bm{Q})$. All the parameters $\bm{\theta}$ to estimate are gathered in the matrices $\bm{A}\in \mathbb{R}^{N\times N}$, $\bm{B}\in \mathbb{R}^{N\times P}$, $\bm{C}\in \mathbb{R}^{M\times N}$, $\bm{D}\in \mathbb{R}^{M\times P}$ and $\bm{Q}\in \mathbb{R}^{P\times P}$. Please note that $\bm{u}_t$ does not necessarily have the same dimension as $\bm{x}_{t}$, and that the structure of matrices $\bm{B}$ and $\bm{D}$ can be used to specify different process and measurement noises; a single $\bm{u}_t$ is useful for formalization. 
% b) precise that we have reached the steady state and present the white noise u_t
As assumed by \citet{glover1974parametrizations}, we consider for theoretical evaluations of identifiability that the output time series $(\bm{y}_t)$ is a stationary process and the system has already reached steady state when the observations begin.
% steady state = stationary distribution
% c) x_0=0 and definition of transfer function
Based on the discrete-time Fourier transform of $(\bm{y}_t)$ and assuming that the initial condition is at rest (i.e. $\bm{x}_0=\bm{0}$), the transfer function writes
\begin{equation}
\label{TransferFunction}
    \bm{H}_s(\bm{\theta})=\bm{C}(s\bm{I}-\bm{A})^{-1}\bm{B}+\bm{D}, \quad \text{with} \quad s\in \mathbb{C}.
\end{equation}
Originally used in a deterministic context, the transfer function can be used to represent dynamic systems \citep{bellman1970on}.  However, if variance parameters are involved in the model, a function of all the parameters needs to be exploited. 
% d) definition of output spectral density
% formule exists in continuous-time (def sarkka) + give the formula in discrete-time + add derivation in supp + same transfer function
This function is provided by the output spectral density \citep{glover1974parametrizations}, which is then given by
\begin{equation}
\label{SpectralDensity}
    \bm{S}(\bm{\theta})=\bm{H}_{s}(\bm{\theta})\bm{Q}\bm{H}_{1/s}^T(\bm{\theta}).
\end{equation}
We investigate here the theoretical identifiability of the SSM. To do that, we first prove that the model is full rank through the symbolic differentiation approach. To that aim, we need to introduce an exhaustive summary \citep{cole2010determining}. Inspired by \citet{glover1974parametrizations}, \citet{barraquand2025identifiability} built an exhaustive summary based on the spectral density of the observation process
\begin{theorem}
\label{OSDES}
    For stochastic linear-time-invariant discrete-time SSMs, the components of the spectral density have the form
    \begin{equation}
        [\bm{S}(\bm{\theta})]_{ij}=\dfrac{\sum_{n=0}^{2N}a_n(\bm{\theta})s^{n}}{\sum_{n=0}^{2N}b_n(\bm{\theta})s^{n}},
    \end{equation}
    and the spectral density exhaustive summary $\bm{\kappa}(\bm{\theta})$ consists of the non-constant coefficients $a_n(\bm{\theta})$ and $b_n(\bm{\theta})$ of the powers of $s$ in the numerators and denominators of $\bm{S}(\bm{\theta})$ (after removing potential common factors). 
\end{theorem}
If the rank $r$ of the derivative matrix $\partial \bm{\kappa}/\partial \bm{\theta}$ is less than the number $p$ of parameters, the model is parameter redundant. By contrast, if $r=p$, the model is said to be full rank and the parameters are theoretically identifiable \citep[][Theorem 2]{cole2010determining}. Now, we need to distinguish two aspects of full rank models. If the model is identifiable everywhere on the parameter space, the model is \textit{essentially} full rank. On the other hand, the model could be \textit{conditionally} full rank if it is identifiable almost everywhere on $\Omega$ \citep[][Theorem 9]{cole2020parameter}. To determine where the model is identifiable, the derivative matrix is written through a PLUR decomposition \citep{corless1997turing,cole2010determining}. The solutions of $\det(\bm{U})=0$ lead to the points of the parameter space where the model is parameter redundant \citep[][Theorem 4]{cole2010determining}. %% Should the PLUR decomposition idea arrive later, perhaps after the intro?
Then, to determine if the model is essentially or conditionally full rank, we use the following result from \citet{cole2020parameter}:
\begin{theorem}
\label{PLURdecomposition}
    For a full rank model, write $\partial \bm{\kappa}/\partial \bm{\theta} = \bm{PLUR}$, where $\bm{P}$ is a permutation matrix, $\bm{L}$ is a lower triangular matrix with ones on the diagonal, $\bm{U}$ is an upper triangular matrix and $\bm{R}$ is a matrix in reduced echelon form. The model is parameter redundant at a point  $\bm{\theta}^{\star}\in\Omega$ if and only if $\det(\bm{U}) = 0$ at $\bm{\theta}^{\star}$, as long as $\bm{L}$, $\bm{U}$ and $\bm{R}$ are defined at $\bm{\theta}^{\star}$.
\end{theorem}

Since there exists an infinite number of PLUR decompositions, \citet{cole2010determining} remark that if $\bm{R}$ is not defined at $\bm{\theta}^{\star}$, then further decomposition of $\partial \bm{\kappa}/\partial \bm{\theta}$ is needed. The Maple's routine \texttt{LUDecomposition} giving only one PLUR decomposition by default, to determine the points in $\Omega$ where the model is not full rank, an alternative is to evaluate the rank of the derivative matrix on the zeros of the equation $\det(\bm{U})=0$.  This uses the fact that all zeroes are provided by a single PLUR decomposition, even if not all matrices may be defined at some of the $\bm{\theta}^{\star}$.

In our previous work \citep{barraquand2025identifiability}, we use Theorem \ref{OSDES} to confirm the theoretical identifiability of univariate and two-dimensional multivariate autoregressive state-space models on $\Omega$ (i.e., the models are full rank at least almost everywhere). In the same vein as \citet{cole2010determining}, to determine if these models are essentially or conditionally full rank, we propose using Theorem \ref{PLURdecomposition}, to write the respective derivative matrices through the PLUR decomposition. Note that while the PLUR decomposition has been used before to study some ecological models (mainly capture-recapture models), it has not been applied previously to stochastic SSMs. Before using the PLUR decomposition, to better illustrate why theoretical and practical identifiability of autoregressive state-space models need to be investigated, we explore the quality of the estimation of various parameters in our ungulate case study.

\section{A motivating example: ungulate population dynamics and competition between species}

\label{CaseStudy}

In this section, we motivate the following simulation studies using data from two competing ungulate species in the Italian Alps, a dataset available as supporting information of \citet{colartti2019longterm}. To that effect, we fit one- and two-variable autoregressive models to population size data in a state-space framework. We use the R package \textbf{MARSS} to fit the models, implementing the Kalman filter and the EM algorithm. The R files (for case study and simulations) and Maple files (for theoretical identifiability and PLUR decomposition) are freely available at \url{https://github.com/julien-gibaud/IdentifiabilityAutoregressiveModels}.

\subsection{Detailed data description and methods}

\begin{figure}
    \centering
    \includegraphics[width=14cm]{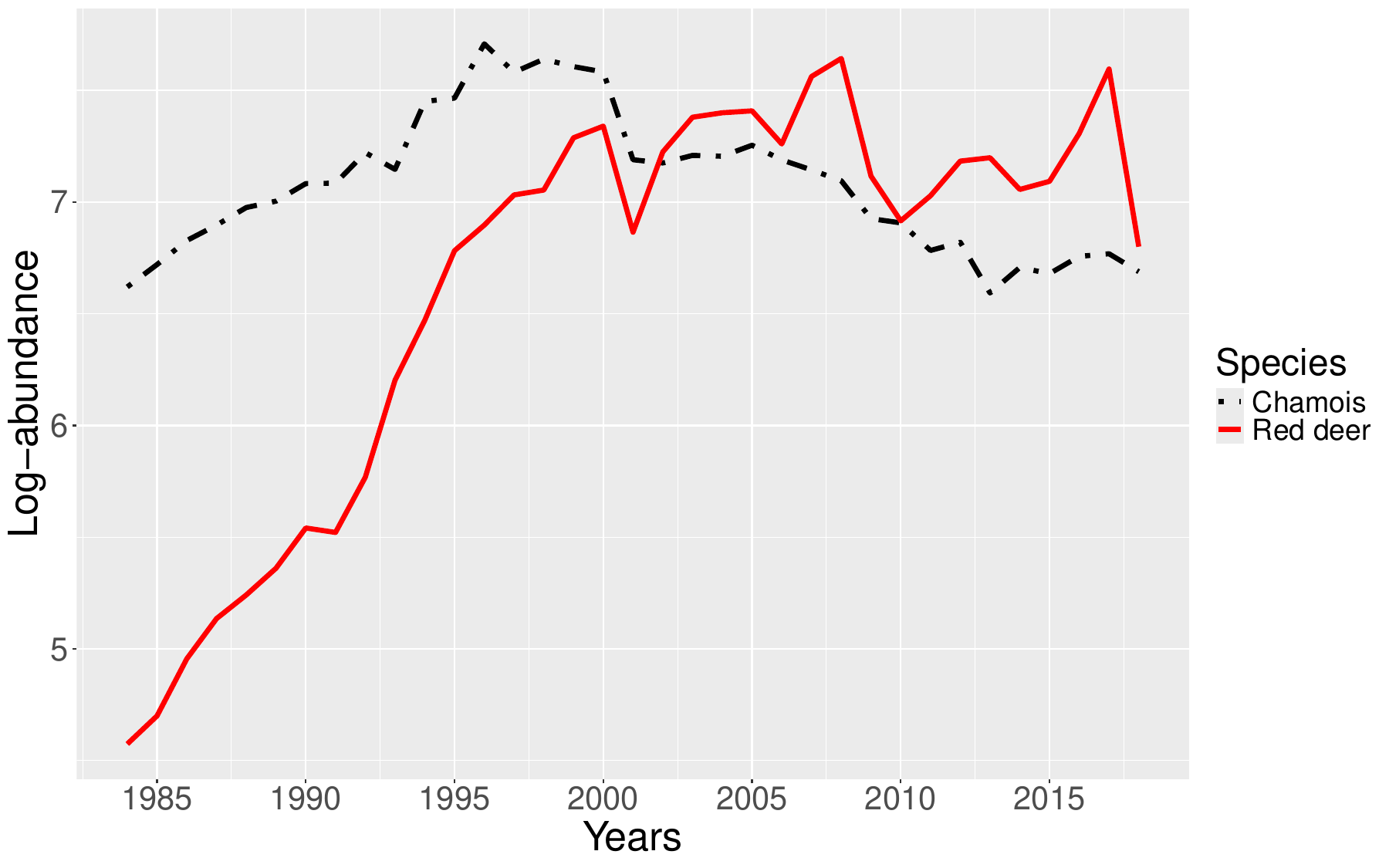}
    \caption{Dynamics of the log-abundance for red deer (\textit{Cervus elaphus}) and chamois (\textit{Rupicapra spp.}) between 1984 and 2018. We use the natural logarithm here. }
    \label{Abund}
\end{figure}

The dataset considered records of the abundance of $N=2$ species (red deer \textit{Cervus elaphus} and chamois \textit{Rupicapra spp.}) over $T=35$ years (from 1984 to 2018) in the Stelvio National Park located in the Central Italian Alps. In Figure \ref{Abund}, we can see that, from 1984 to 2001, the numbers of the two ungulate species initially increased, followed by a stagnation and eventually a decrease of the number of chamois apparently associated with a slight increase or stability in the number of deers.  According to \citet{ferretti2018joint}, this pattern suggests a negative impact of red deer on chamois, which can be further investigated using competition models. To fit the model given by Equations (\ref{StateEquation}-\ref{ObservationEquation}) to data, observations are first log-transformed \citep[a classical choice, see ][for justifications]{Ives2003estimating}. In this way, multiplicative population growth processes become additive and the variation in population size, which is typically lognormal in shape, has an appropriate distribution. 

Following \citet{knape2008estimability}, \citet{AugerMethe2016state} and \citet{colartti2019longterm}, we first separately fit the univariate autoregressive model of order one (AR(1)) to each species time series . This model considers the latent process
\begin{equation}
\label{AR1states}
  x_{t+1}=\mu+\rho x_t +\varepsilon_t, \quad \varepsilon_t \sim \mathcal{N}(0,\sigma^2_{\varepsilon})  
\end{equation}
where $x_t$ is the log-transformed population abundance, and the observation equation
\begin{equation}
\label{AR1observations}
    y_t=x_t+\eta_t,\quad \eta_t \sim \mathcal{N}(0,\sigma^2_{\eta}).
\end{equation}
In a second step, inspired by the Multivariate AutoRegressive Model (MAR(1)) presented by \citet{Ives2003estimating} to estimate interaction between species, we consider the following state process
\begin{equation}
\label{MAR(1)Latent}
    \bm{x}_{t+1}=\begin{pmatrix}
        \mu_1\\
        \mu_2
    \end{pmatrix}+\begin{pmatrix}
    a_{11} & a_{12}\\
    a_{21} & a_{22}
\end{pmatrix}\bm{x}_t+\bm{\varepsilon}_t,\quad \bm{\varepsilon}_t\sim\mathcal{N}(\bm{0},\sigma^2_{\varepsilon}\bm{I}_2),
\end{equation}
where elements $a_{ij}$ give the effect of the (log-)abundance of species $j$ on the population growth rate of species $i$. In order to have a state-space form, we now assume that all species are observed with error, with the same observation variance for all species, that is,
\begin{equation}
\label{MAR(1)Observation}
    \bm{y}_t=\bm{x}_t+\bm{\eta}_t,\quad \bm{\eta}_t\sim \mathcal{N}(\bm{0},\sigma^2_{\eta}\bm{I}_2).
\end{equation}
Since the initial values are unknown, in this application $\bm{x}_0$ is considered as a parameter and will be estimated. Parameters are estimated through the \textbf{MARSS} package and confidence intervals are given by a parametric bootstrap.

\subsection{Results and interpretation}

\label{ResultsCaseStudy}

Table \ref{RealDataAR1} presents the estimates of the AR(1) model for the two species. The results are very similar across species. The autocorrelation parameters are smaller than one, meaning that the dynamics are estimated to be stationary. \citet{knape2008estimability} and \citet{AugerMethe2016state} assume that the observation process is stationary and that $x_0=0$. With these assumptions, they show that the autocorrelation parameter is difficult to estimate. However, here, in spite of the non-stationarity and $x_0\neq0$, all  parameters have a weak standard deviation obtained through the parametric bootstrap. Estimates of the MAR(1) model are given in Table \ref{RealDataMAR1}. As expected based on previous work \citep{ferretti2018joint, colartti2019longterm}, the effect $a_{21}$ of the abundance of red deer on the growth rate of chamois is estimated to be negative. With these estimated parameters, autocorrelation parameters and eigenvalues of matrix $\bm{A}=(a_{ij})$ belong to the unit sphere, meaning that the univariate and multivariate dynamics eventually reach a steady state.

%\begin{table}
%\caption{Estimated parameters by the AR(1) model for the log-abundance of red deer and chamois. The mean, standard deviation and 95\% confidence interval are given over a thousand bootstrap.}
%\label{RealDataAR1}
%\centering
%    \begin{tabular}{|c|c|c|}
%    \hline
%       Parameters            & Red deer & Confidence intervals\\
%    \hline
%    $\rho$                   &  1.0050 (0.0100) & [1.0044, 1.0056]\\
%    $\sigma^2_{\varepsilon}$ &  0.0472 (0.0194) & [0.0460, 0.0484]\\
%    $\sigma^2_{\eta}$        &  0.0069 (0.0093) & [0.0063, 0.0074]\\
%    $x_0$                    &  4.5505 (0.2676) & [4.5339, 4.5671]\\
%    \hline 
%      Parameters             & Chamois &  Confidence interval\\   
%    \hline
%    $\rho$                   &  0.9999 (0.0029) & [0.9997, 1.0001]\\
%    $\sigma^2_{\varepsilon}$ &  0.0100 (0.0046) & [0.0097, 0.0103]\\
%    $\sigma^2_{\eta}$        &  0.0022 (0.0024) & [0.0020, 0.0023]\\
%    $x_0$                    &  6.6262 (0.1256) & [6.6184, 6.6340]\\
%    \hline
%    \end{tabular}
%\end{table}

\begin{table}
\caption{Estimated parameters by the AR(1) model for the log-abundance of red deer and chamois. The mean, standard deviation and 95\% confidence interval are given over a thousand bootstrap.}
\label{RealDataAR1}
\centering
    \begin{tabular}{|c|c|c|}
    \hline
       Parameters            & Red deer & Confidence intervals\\
    \hline
    $\mu$                    & 0.8005 (0.2739) & [0.7835, 0.8175] \\
    $\rho$                   & 0.8902 (0.0418) & [0.8876, 0.8928] \\
    $\sigma^2_{\varepsilon}$ & 0.0169 (0.0139) & [0.0160, 0.0178] \\
    $\sigma^2_{\eta}$        & 0.0206 (0.0127) & [0.0198, 0.0214] \\
    $x_0$                    & 4.1814 (0.2862) & [4.1637, 4.1992] \\
    \hline 
      Parameters             & Chamois &  Confidence interval\\   
    \hline
    $\mu$                    & 0.5330 (0.2782) & [0.5157, 0.5503] \\
    $\rho$                   & 0.9255 (0.0396) & [0.9231, 0.9280] \\
    $\sigma^2_{\varepsilon}$ & 0.0094 (0.0045) & [0.0091, 0.0097] \\
    $\sigma^2_{\eta}$        & 0.0023 (0.0026) & [0.0021, 0.0024] \\
    $x_0$                    & 6.5791 (0.1393) & [6.5705, 6.5878] \\
    \hline
    \end{tabular}
\end{table}

%\begin{table}
%\caption{Estimated parameters by the MAR(1) model for the log-abundance of red deer and chamois. The mean, standard deviation and 95\% confidence interval are given over a thousand bootstrap.}
%\label{RealDataMAR1}
%\centering
%    \begin{tabular}{|c|c|c|}
%    \hline 
%    Parameters & Estimates & Confidence intervals\\
%    \hline
%    $a_{11}$                 & 0.8810 (0.0317)   & [0.8790, 0.8830] \\
%    $a_{12}$                 & 0.1216 (0.0293)  & [0.1197, 0.1234]\\ 
%    $a_{21}$                 & -0.0482 (0.0324) & [-0.0502, -0.0462]\\
%    $a_{22}$                 & 1.0446 (0.0303)  & [1.0427, 1.0464]\\
%    $\sigma^2_{\varepsilon}$ & 0.0074 (0.0055)  & [0.0070, 0.0077]\\
%    $\sigma^2_{\eta}$        & 0.0141 (0.0056)  & [0.0137, 0.0144]\\
%    $x_{01}$                 & 4.2263 (0.2024)  & [4.2138, 4.2389]\\ 
%    $x_{02}$                 & 6.5464 (0.1728)  & [6.5357, 6.5571]\\
%    \hline  
%    \end{tabular}
%\end{table}
%% Verifier la val propre dominante de A

\begin{table}
\caption{Estimated parameters by the MAR(1) model for the log-abundance of red deer and chamois. The mean, standard deviation and 95\% confidence interval are given over a thousand bootstrap.}
\label{RealDataMAR1}
\centering
    \begin{tabular}{|c|c|c|}
    \hline 
    Parameters & Estimates & Confidence intervals\\
    \hline
    $\mu_1$                  & -0.2098 (0.3006) & [-0.2284, -0.1911] \\
    $\mu_2$                  & 0.4034 (0.3141)  & [0.3839, 0.4229] \\
    $a_{11}$                 & 0.8876 (0.0259)  & [0.8860, 0.8892] \\
    $a_{12}$                 & 0.1449 (0.0475)  & [0.1420, 0.1478] \\ 
    $a_{21}$                 & -0.0611 (0.0248) & [-0.0626, -0.0595] \\
    $a_{22}$                 & 1.0003 (0.0450)  & [0.9975, 1.0031] \\
    $\sigma^2_{\varepsilon}$ & 0.0032 (0.0037)  & [0.0030, 0.0035] \\
    $\sigma^2_{\eta}$        & 0.0183 (0.0056)  & [0.0179, 0.0186] \\
    $x_{01}$                 & 4.2552 (0.2018)  & [4.2427, 4.2678] \\ 
    $x_{02}$                 & 6.4516 (0.1763)  & [6.4407, 6.4625] \\
    \hline  
    \end{tabular}
\end{table}

\begin{figure}
    \centering
    \includegraphics[width=15cm]{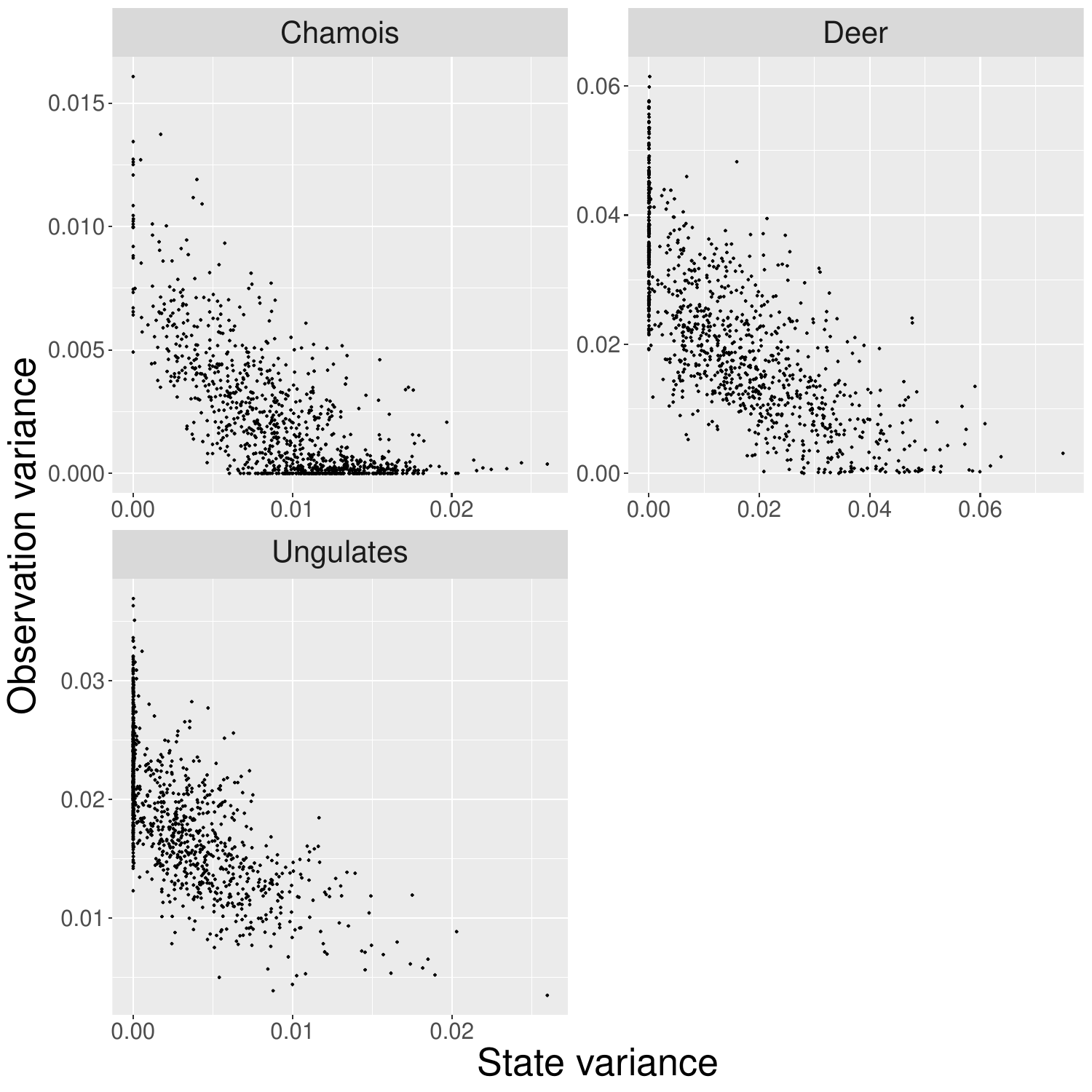}
    \caption{Observations variances with respect to state variances for the estimates given by parametric bootstraps.}
    \label{VariancesCaseStudy}
\end{figure}

For the AR(1) model, state variance parameters are estimated slightly lower than observation process variance parameters while remaining generally weak (on the untransformed scale, process error variance implies that abundance values remain within $\pm 30\%$ of the mean 95\% of the time), and in line with the simulated values in other parts of this article. For the MAR(1) model, both variance terms are lower, suggesting that more variance is captured by this model, which contains more parameters due to interactions between species. Figure \ref{VariancesCaseStudy} shows the variance estimates over a thousand repetitions of bootstrap. Even if the standard deviations are weak, we can observe that a negative correlation exists between observation and state variance estimators. This is a source of non-identifiability since several pairs of variances lead to the same total variance. Section \ref{ResultsAR1} gives more details on this correlation based on simulated data. Other studies have shown that variance estimators are linked \citep{dennis2006estimating, dennis2010replicated, AugerMethe2016state, certain2018how}, though the plots presented here re-demonstrate this fact more directly. 

%\begin{figure}
%    \centering
%    \includegraphics[width=15cm]{Figures/VariancesCaseStudy.pdf}
%    \caption{Observations variances with respect to state variances for the estimates given by bootstraps.}
%    \label{VariancesCaseStudy}
%\end{figure}

Graphs and estimates for this empirical case study demonstrate two features that in our opinion deserve further study. First, the studied dynamics clearly show an initial nonstationary phase of increase followed by a slowing down close to the species carrying capacity, which should stabilize eventually (although this is perhaps not observed fully in the time series). To our knowledge, such time series are many, and some biologists in other contexts even believe that the initial nonstationary phase contains more information than the following stationary phase, in particular in a multispecies context \citep{cao2017HumanGut}. This suggests that many of such models will be applied to time series including an initial transient phase, which may have more signal to infer interactions between species or more generally model compartments. Second, there is a negative correlation between observation and state variance estimators suggesting difficulties in estimating in practice both of these variances, and perhaps other parameters. In the following, we further investigate these two aspects, estimation in a (partially) nonstationary setting and how it interacts with practical identifiability issues. We focus in the main text on simulating short time series as those usually obtained in ecology and other fields where each time point is costly (but we have also considered longer time series shown in Appendix \ref{LongSimulations}).  

\section{Identifiability properties of the AR(1) model}

\label{SectionAR1}

In this section, we first show the theoretical identifiability of the autoregressive model of order one (AR(1)) using earlier results \citep{barraquand2025identifiability}, and then we illustrate through simulation-based studies the estimation or practical identifiability issues of this model. The simulations are also performed using the R package \textbf{MARSS} \citep{holmes2012MARSS}.

\subsection{Proof of the theoretical identifiability of the AR(1) model}

\label{ThereticalAR1}

As in Section \ref{TheoreticalContext}, we need to assume here that $\bm{x}_0=0$ and that the dynamics is already at steady state to determine the formal intrinsic identifiability (and $\bm{x}$ represents a centered variable). In simulations on time series of length $T=100$ and where the intercept is set to zero, \citet[][Figure 1]{knape2008estimability} shows that $\rho=0$ is the most difficult parameter to estimate, in a stationary setting. The following theoretical results allow to understand where these estimation issues come from.

To match Equations (\ref{StateEquation}-\ref{ObservationEquation}), we set $A=\rho$, $\bm{B}=(1\,\,0)$, $C=1$, $\bm{D}=(0\,\,1)$, $\bm{u}_t^{\top}=(\varepsilon_t\,\,\eta_t)$  and
\begin{equation}
    \bm{Q}=\begin{pmatrix}
    \sigma^2_{\varepsilon} & 0\\
    0 & \sigma^2_{\eta}
\end{pmatrix}.
\end{equation}
The vector of parameters is $\bm{\theta}=(\rho, \sigma^2_{\eta}, \sigma^2_{\varepsilon})$. The output spectral density is given by
\begin{equation}
    \bm{S}(\bm{\theta})=\dfrac{-\rho\sigma^2_{\eta}s^2+(\rho^2\sigma^2_{\eta}+\sigma^2_{\eta}+\sigma^2_{\varepsilon})s-\rho\sigma^2_{\eta}}{-\rho s^2+( \rho^2+1)s-\rho}.
\end{equation}
Removing the equal coefficients of the output spectral density, the exhaustive summary writes
\begin{equation}
    \bm{\kappa}(\bm{\theta})=\begin{pmatrix}
    -\rho\sigma^2_{\eta}\\
    \rho^2\sigma^2_{\eta}+\sigma^2_{\eta}+\sigma^2_{\varepsilon}\\
    -\rho\\
    \rho^2+1
\end{pmatrix}.
\end{equation}
The derivative matrix
\begin{equation}
    \dfrac{\partial\bm{\kappa}}{\partial \bm{\theta}}=\begin{pmatrix}
    -\sigma^2_{\eta} & 2\rho\sigma^2_{\eta} & -1 & 2\rho\\
    -\rho & \rho^2+1 & 0 & 0\\
    0 & 1 & 0 & 0
\end{pmatrix}
\end{equation}
has rank $r=3$ almost everywhere (Maple's default), and as there are three parameters, this model is in general full rank. The derivative matrix is decomposed as 
\begin{equation}
    \dfrac{\partial\bm{\kappa}}{\partial \bm{\theta}}=\bm{PLUR}
\end{equation}
where
\begin{equation}
    \bm{P}=\begin{pmatrix}
        1 & 0 & 0\\
        0 & 1 & 0\\
        0 & 0 & 1
    \end{pmatrix},\quad \bm{L}=\begin{pmatrix}
        1 & 0 & 0\\
        \rho/\sigma^2_{\eta} & 1 & 0\\
        0 & -1/(\rho^2-1) & 1
    \end{pmatrix},
\end{equation}
and
\begin{equation}
    \bm{U}=\begin{pmatrix}
        -\sigma^2_{\eta} & 2\rho\sigma^2_{\eta} & -1\\
        0 & -\rho^2+1 & \rho/\sigma^2_{\eta}\\
        0 & 0 & \rho/(\rho^2-1)\sigma^2_{\eta}
    \end{pmatrix}, \quad 
    \bm{R}=\begin{pmatrix}
        1 & 0 & 0 & 0\\
        0 & 1 & 0 & 0\\
        0 & 0 & 1 & -2\rho
    \end{pmatrix}
\end{equation}
Finally, $\det(\bm{U}) = \rho$ and therefore the model is conditionally full rank and parameter redundant for $\rho=0$ (Theorem \ref{PLURdecomposition}).

\subsection{Simulation in a stationary regime with initial value at rest}
\label{SteadyStateSimu}

In this simulation, we consider the AR(1) model in the same theoretical context as Section \ref{TheoreticalContext} and Section \ref{ThereticalAR1}. That is, the initial condition and the intercept are respectively set at $x_0=0$ and $\mu=0$ and the system is in steady state. Following the model given by equations (\ref{AR1states}-\ref{AR1observations}), we simulate 1000 time series with $T=50$ observations. The three parameters are modified with $\rho\in\{0, 0.45, 0.7\}$, $\sigma^2_{\varepsilon}\in\{0.01, 0.5\}$ and $\sigma^2_{\eta}\in\{0.1, 0.5\}$. %The aim of this simulation is to compare the estimates when the model is parameter redundant ($\rho=0$) with the estimates of the full rank model.
The aim of this simulation is to compare the estimates when the model is parameter redundant ($\rho=0$) vs. when the model is full rank ($\rho\in\{0.45, 0.7\}$).
Table \ref{Simulation1} summarizes the mean values and standard deviations of the estimates.

\begin{table}
\caption{Mean values and standard deviations (in parentheses) over a thousand  repetitions, for $x_0=0$ and steady state. Each set of three lines is a single parameter set.}
\label{Simulation1}
\centering
    \begin{tabular}{|c|c|c|c|c|}
    \hline
                             & True & Estimated     & True & Estimated\\
    \hline
    $\rho$                   & 0    & 0.025 (0.409) & 0    & 0.063 (0.436) \\
    $\sigma^2_{\varepsilon}$ & 0.01 & 0.051 (0.033) & 0.5  & 0.412 (0.319) \\
    $\sigma^2_{\eta}$        & 0.1  & 0.055 (0.033) & 0.5  & 0.543 (0.329) \\
    \hline                         
    \hline
    $\rho$                   & 0.45 & 0.132 (0.425) & 0.45 & 0.457 (0.291) \\
    $\sigma^2_{\varepsilon}$ & 0.01 & 0.049 (0.034) & 0.5  & 0.536 (0.369) \\
    $\sigma^2_{\eta}$        & 0.1  & 0.058 (0.034) & 0.5  & 0.438 (0.330) \\
    \hline
    \hline
    $\rho$                   & 0.7  & 0.298 (0.453) & 0.7  & 0.649 (0.205) \\
    $\sigma^2_{\varepsilon}$ & 0.01 & 0.044 (0.035) & 0.5  & 0.579 (0.348) \\
    $\sigma^2_{\eta}$        & 0.1  & 0.065 (0.036) & 0.5  & 0.419 (0.292) \\
    \hline
    \end{tabular}
\end{table}

\subsection{Simulations including a transient phase}
\label{SimuTransientAR1}

Now, our simulations focus on the estimates when the dynamics include a transient phase, which is the situation before reaching the steady state. We still simulate 1000 time series on $T=50$ observations. The initial condition is here fixed at $x_0\in\{5,10\}$ while the parameters are compared through $\rho\in\{0.45, 0.9\}$, $\sigma^2_{\varepsilon}\in\{0.01, 0.5\}$ and $\sigma^2_{\eta}\in\{0.1, 0.5\}$. In this simulation, we want to compare the estimates when a transient phase is included with the estimates when the dynamics are only at steady state as in Section \ref{SteadyStateSimu}. The mean values and standard deviations of the estimates for this simulation are stored in Table \ref{Simulation2}.

\begin{table}
\caption{Mean values and standard deviations in parenthesis over a thousand  repetitions, for $x_0\in\{5,10\}$ and transient phase.}
\label{Simulation2}
\centering
    \begin{tabular}{|c|c|c|c|c|c|}
    \hline
    &                         & True & Estimated     & True & Estimated\\                     
    \hline
    \multirow{6}{*}{$x_0=5$}
    &$\rho$                   & 0.45 & 0.448 (0.047) & 0.45 & 0.449 (0.143) \\
    &$\sigma^2_{\varepsilon}$ & 0.01 & 0.016 (0.022) & 0.5  & 0.485 (0.352) \\
    &$\sigma^2_{\eta}$        & 0.1  & 0.091 (0.031) & 0.5  & 0.492 (0.336) \\
    \cline{2-6}
    &$\rho$                   & 0.9  & 0.899 (0.010) & 0.9  & 0.880 (0.059) \\
    &$\sigma^2_{\varepsilon}$ & 0.01 & 0.008 (0.008) & 0.5  & 0.487 (0.266) \\
    &$\sigma^2_{\eta}$        & 0.1  & 0.103 (0.025) & 0.5  & 0.505 (0.238) \\
    \hline   
    \hline
    \multirow{6}{*}{$x_0=10$}
    &$\rho$                   & 0.45 & 0.449 (0.023) & 0.45 & 0.448 (0.080) \\
    &$\sigma^2_{\varepsilon}$ & 0.01 & 0.016 (0.021) & 0.5  & 0.465 (0.322) \\
    &$\sigma^2_{\eta}$        & 0.1  & 0.091 (0.031) & 0.5  & 0.512 (0.320) \\
    \cline{2-6}
    &$\rho$                   & 0.9  & 0.900 (0.005) & 0.9  & 0.893 (0.031) \\
    &$\sigma^2_{\varepsilon}$ & 0.01 & 0.008 (0.008) & 0.5  & 0.458 (0.244) \\
    &$\sigma^2_{\eta}$        & 0.1  & 0.103 (0.025) & 0.5  & 0.525 (0.232) \\
    \hline   
    \end{tabular}
\end{table}

\subsection{Results of the AR(1) simulations}
\label{ResultsAR1}

\begin{figure}
    \centering
    \includegraphics[width=15cm]{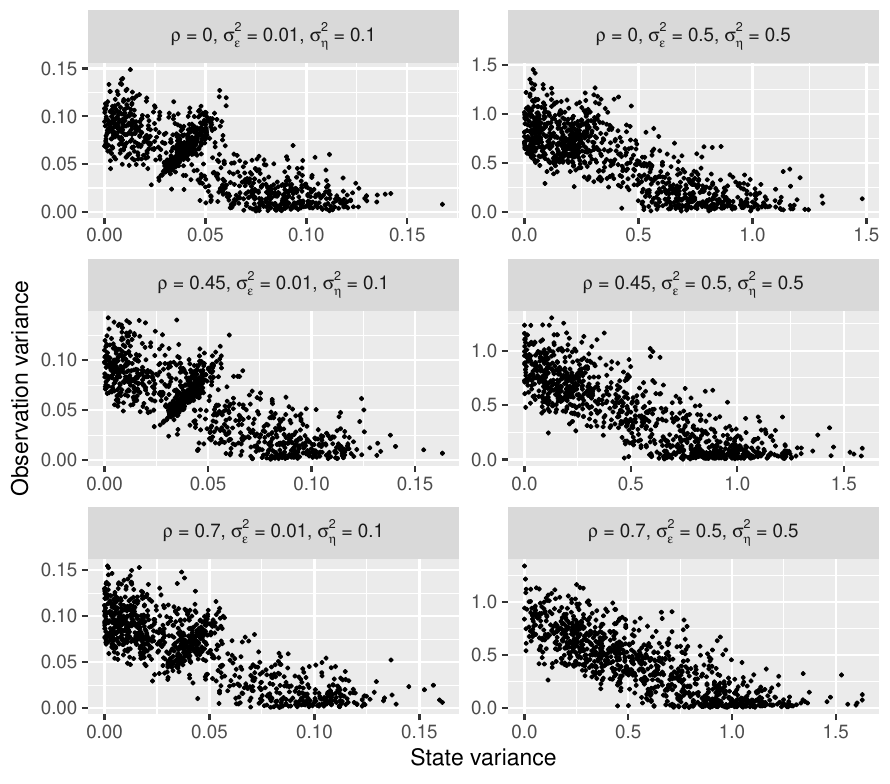}
    \caption{Correlation between the variance parameter estimators when the dynamics is in stationary regime for $\rho\in\{0, 0.45, 0.7\}$, $\sigma^2_{\varepsilon}\in\{0.01, 0.1\}$ and $\sigma^2_{\eta}\in\{0.1, 0.5\}$ }
    \label{fig1}
\end{figure}

In Table \ref{Simulation1}, we observe the estimates for a simulation study with $x_0=0$ and steady state. The cases $\rho=0$ numerically illustrate that the model is parameter redundant at this specific $\rho$ value, which makes the parameter $\rho$ hard to estimate around that value. Indeed, the standard deviations of $\hat{\rho}$ are large for strong or weak variances meaning that the estimate $\hat{\rho}$ can be far from its true value, covering the whole interval $[-1, 1]$).
%from -1 to 1). 
When $\rho\in\{0.45, 0.7\}$, the estimates of $\rho$ are quite poor if the variances are simulated close to 0. In contrast, if the total variance is sufficiently large, $\hat{\rho}$ is centered around the true value and the standard deviations decrease. \citet[][Figure 1]{AugerMethe2016state} support these observations by well estimating $\rho$ when the total variance is far from 0. Figure \ref{fig1} presents negative correlations between the estimators of the variance parameters for each case. Effectively, an overestimated measurement variance is compensated by an underestimated process variance (and vice versa) meaning that the two variance parameters are individually indistinguishable. 

To show the usefulness of including a transient phase (after perturbation, or starting away from steady state) in the time series used for estimation, we simulate a dynamics with an initial value set at $x_0\in\{5,10\}$. Table \ref{Simulation2} recapitulates the estimates for this simulation. Here, we notice that the parameters are much better estimated than in Section \ref{SteadyStateSimu}. Furthermore, we see that the more the initial value is far from 0, the better the estimation of the autoregressive parameter. These results tend to confirm findings of \citet{stein2013intestinal} who found that perturbations to the system dynamics can help to better predict and/or estimate the model parameters. Contrary to our previous simulations (Table \ref{Simulation1}), estimates are now closer to their true values even when variance parameters are close to 0. The compensation between variance estimators is always observed, on the other hand, and Appendix \ref{AdditionalGraphs} gives additional graphs of these negative correlations.

Since the identifiability properties of the AR(1) model have been explored, we want to know if these results generalize to the multivariate case.

\section{Identifiability properties of the MAR(1) model}

\label{SectionMAR1}

In this section, we first show the theoretical identifiability of the multivariate autoregressive model of order one (MAR(1)), then we illustrate through simulations the estimation issues of this model. 

\subsection{Theoretical identifiability}
\label{TeoreticalIdentifiabilityMAR1}

Using the same framework as Equations (\ref{StateEquation}-\ref{ObservationEquation}), the matrices are given by
\begin{equation}
    \bm{A} =\begin{pmatrix}
        a_{11} & a_{12}\\
        a_{21} & a_{22}
    \end{pmatrix}, \bm{B}=\begin{pmatrix}
        1 & 0 & 0 & 0\\
        0 & 1 & 0 & 0
    \end{pmatrix}, \bm{C}=\begin{pmatrix}
        1 & 0\\
        0 & 1
    \end{pmatrix}, \bm{D}=\begin{pmatrix}
        0 & 0 & 1 & 0\\
        0 & 0 & 0 & 1
    \end{pmatrix}
\end{equation}
and $\bm{u}_t^{\top}=(\bm{\varepsilon}_t^{\top}\,\,\bm{\eta}_t^{\top})\sim\mathcal{N}(\bm{0}, \bm{Q})$, where $\bm{Q}$ is the block diagonal matrix
\begin{equation}
    \bm{Q}=\begin{pmatrix}
    \sigma^2_{\varepsilon}\bm{I}_2 & \bm{0}\\
    \bm{0} & \sigma^2_{\eta}\bm{I}_2
\end{pmatrix}.
\end{equation}
The vector of parameters is $\bm{\theta}=(a_{11},a_{12},a_{21},a_{22},\sigma^2_{\eta}, \sigma^2_{\varepsilon})$. Intercept $\bm{\mu}$ is set to $\bm{0}$. Removing the equal coefficients of the output spectral density, the exhaustive summary writes
\begin{align*}
   & \bm{\kappa}(\bm{\theta})=   \\
   &\begin{pmatrix}
    (a_{11}a_{22}-a_{12}a_{21})\sigma^2_{\eta}\\
    -(a_{11}+a_{22})(a_{11}a_{22}-a_{12}a_{21}+1)\sigma^2_{\eta}-a_{22}\sigma^2_{\varepsilon}\\
    ((a_{11}^2+1)a_{22}^2+(-2a_{12}a_{21}+2)a_{11}a_{22}+a_{12}^2a_{21}^2+a_{11}^2+1)\sigma^2_{\eta}+(a_{12}^2+a_{22}^2+1)\sigma^2_{\varepsilon}\\
    a_{11}a_{22}-a_{12}a_{21}\\
    -(a_{11}+a_{22})(a_{11}a_{22}-a_{12}a_{21}+1)\\
    (a_{11}a_{22}-a_{12}a_{21})^2+(a_{11}+a_{22})^2+1\\
    a_{12}\sigma^2_{\varepsilon}\\
    -(a_{11}a_{22}+a_{12}a_{21})\sigma^2_{\epsilon}\\
    a_{21}\sigma^2_{\varepsilon}\\
    -(a_{11}+a_{22})(a_{11}a_{22}-a_{12}a_{21}+1)\sigma^2_{\eta}-a_{11}\sigma^2_{\varepsilon}\\
    ((a_{22}^2+1)a_{11}^2+(-2a_{12}a_{21}+2)a_{11}a_{22}+a_{12}^2a_{21}^2+a_{22}^2+1)\sigma^2_{\eta}+(a_{11}^2+a_{21}^2+1)\sigma^2_{\varepsilon}
\end{pmatrix} \nonumber
\end{align*}
We compute the derivative matrix and we calculate the rank with Maple (which by default computes the rank almost everywhere). As the derivative matrix has rank $r=6$, and there are six parameters, this model is not parameter redundant almost everywhere. All derivation details are available with the Maple files on \href{https://github.com/julien-gibaud/IdentifiabilityAutoregressiveModels}{GitHub}. 

After the $\bm{PLUR}$ decomposition of $\partial \bm{\kappa}/\partial \bm{\theta}$, we found that
\begin{equation*}
    \det(\bm{U)}=-(a_{11}a_{22}-a_{12}a_{21}+1)a_{12}\sigma^4_{\varepsilon}(a_{11}a_{22}-a_{12}a_{21})(a^2_{12}+a^2_{22}-1).
\end{equation*}
We calculate the rank of the derivative matrix $\partial \bm{\kappa}/\partial \bm{\theta}$ evaluated on the zeros of the equation $\det(\bm{U})=0$ and we find that the model is not full rank only for $\sigma^2_{\varepsilon}=0$. The explicit formulations of the matrices $\bm{P}$, $\bm{L}$, $\bm{U}$ and $\bm{R}$ are given in Appendix \ref{PLURdecompositionMAR1}.

\subsection{MAR(1) simulation}

In this simulation, we consider the MAR(1) model.  The initial condition is modified over  $\bm{x}_0\in\{(0,0); (-5,5);(-10,10)\}$. Following the model given by equations (\ref{MAR(1)Latent}-\ref{MAR(1)Observation}), we simulate 1000 time series with $T=50$ observations. The parameters $a_{11}=-1.5$, $a_{12}=0.7$, $a_{21}=-4$ and $a_{22}=2$ are set such that the eigenvalues of matrix $\bm{A}$ belong to the unit sphere (i.e., the model is eventually stationary). The aim of this simulation is to compare the estimates when the initial condition departs from $(0,0)$ and for strong or weak variance parameters. Moreover, the case $\sigma^2_{\varepsilon}=0.01$ illustrates estimation issues when the model is theoretically non-indentifiable for a specific, close parameter value. Table \ref{Simulation3} gives the mean values and standard deviations of the estimates.

\begin{table}
\caption{Mean values and standard deviations in parenthesis over a thousand repetitions. }
\label{Simulation3}
\centering
    \begin{tabular}{|c|c|c|c|c|c|c|c|}
    \hline
    &                         & True & Estimated     & True & Estimated       & True & Estimated\\                     
    \hline
    \multirow{6}{*}{$\bm{x}_0=\begin{pmatrix}
        0\\
        0
    \end{pmatrix}$}
    &$a_{11}$                 & -1.5 & -1.090 (1.055) & -1.5 & -0.006 (0.789) & -1.5 & -1.541 (0.313)\\
    &$a_{12}$                 & 0.7  & 0.599 (0.450)  & 0.7  & 0.177 (0.750)  & 0.7  & 0.724 (0.143)\\
    &$a_{21}$                 & -4   & -2.892 (2.908) & -4   & -0.100 (1.709) & -4   & -4.097 (0.786)\\
    &$a_{22}$                 & 2    & 1.640 (0.980)  & 2    & 0.548 (0.741)  & 2    & 2.027 (0.288)\\
    &$\sigma^2_{\varepsilon}$ & 0.01 &  0.017 (0.020) & 0.01 & 0.217 (0.306)  & 0.5  & 0.495 (0.180)\\
    &$\sigma^2_{\eta}$        & 0.1  & 0.094 (0.023)  & 1    & 0.739 (0.287)  & 0.5  & 0.475 (0.108)\\
    \hline
    \hline
    \multirow{6}{*}{$\bm{x}_0=\begin{pmatrix}
        -5\\
        5
    \end{pmatrix}$}
    &$a_{11}$                 & -1.5 & -1.502 (0.031) & -1.5 & -1.530 (0.090) & -1.5 & -1.504 (0.102)\\
    &$a_{12}$                 & 0.7  & 0.703 (0.025)  & 0.7  & 0.755 (0.080)  & 0.7  & 0.706 (0.056)\\
    &$a_{21}$                 & -4   & -3.996 (0.063) & -4   & -3.885 (0.198) & -4   & -4.000 (0.162)\\
    &$a_{22}$                 & 2    & 2.002 (0.025)  & 2    & 2.037 (0.075)  & 2    & 2.001 (0.061)\\
    &$\sigma^2_{\varepsilon}$ & 0.01 & 0.009 (0.003)  & 0.01 & 0.009 (0.008)  & 0.5  & 0.477 (0.110)\\
    &$\sigma^2_{\eta}$        & 0.1  & 0.097 (0.021)  & 1    & 0.974 (0.178)  & 0.5  & 0.483 (0.107)\\
    \hline
    \hline
    \multirow{6}{*}{$\bm{x}_0=\begin{pmatrix}
        -10\\
        10
    \end{pmatrix}$}
    &$a_{11}$                 & -1.5 & -1.501 (0.016) & -1.5 & -1.518 (0.045) & -1.5 & -1.502 (0.058)\\
    &$a_{12}$                 & 0.7  & 0.702 (0.013)  & 0.7  & 0.729 (0.040)  & 0.7  & 0.703 (0.032)\\
    &$a_{21}$                 & -4   & -3.997 (0.032) & -4   & -3.945 (0.099) & -4   & -3.999 (0.086)\\
    &$a_{22}$                 & 2    & 2.001 (0.012)  & 2    & 2.021 (0.038)  & 2    & 2.001 (0.032)\\
    &$\sigma^2_{\varepsilon}$ & 0.01 & 0.009 (0.003)  & 0.01 & 0.009 (0.008)  & 0.5  & 0.476 (0.106)\\
    &$\sigma^2_{\eta}$        & 0.1  & 0.097 (0.021)  & 1    & 0.973 (0.177)  & 0.5  & 0.484 (0.108)\\
    \hline
    \end{tabular}
\end{table}

\subsection{Results for simulated MAR(1)}

Table \ref{Simulation3} gives the estimates of the MAR(1) model when the observations are taken only at steady state (case $\bm{x}_0=(0,0)$) and when a transient phase is included in the time series. As in Section \ref{SteadyStateSimu}, we observe that the $a_{ij}$'s have estimates far from their true values when the dynamics are only at steady state and $\sigma^2_{\varepsilon}$ is close to 0. If the latent variance parameter is simulated stronger, parameter estimators are centered around their true values but standard deviations remain large. The fact that the farther the initial condition from $(0,0)$, the better the parameters are estimated is consistent with the estimates for this simulation. Indeed, for $\bm{x}_0\in\{(-5,5);(-10,10)\}$ the estimates are very close to their true values and the standard deviations shrink, especially when the variance parameters are small. However, contrary to Section \ref{SteadyStateSimu}, the compensation between  variance parameter estimators is not observed here, meaning that it is easier to separate the state variance from the observation variance in multivariate models (at least if the individual species dynamics share some variance parameters as done here). Appendix \ref{AdditionalGraphs} presents a graph of $\hat{\sigma}_{\eta}^2$ with respect to $\hat{\sigma}_{\varepsilon}^2$ in this MAR(1) context.

\section{Discussion}\label{Discussion}

In this paper, we investigate estimation issues of autoregressive models, which persist even if they are theoretically identifiable almost everywhere in the parameter space. We first tackle specific points in parameter space for which parameter estimation is expected to fail. Thanks to the exhaustive summary proposed by \citet{barraquand2025identifiability} combined to the PLUR decomposition from \citet{cole2020parameter}, we show that the point of parameter space that is most problematic is, for the univariate state-space autoregressive model, $\rho=0$, since there is no formal identifiability of parameters. To our knowledge, this is the first formal proof of non-identifiability for $\rho = 0$ using exhaustive summaries. \citet{knape2008estimability} provided some intuition of why $\rho = 0$ is not identifiable: the state-space AR(1) model for $\rho = 0$ is then $y_t \sim \mathcal{N}(\mu, \sigma^2_\epsilon+\sigma^2_\eta)$ i.i.d., which makes it easy to guess that $\sigma^2_\epsilon$ and $\sigma^2_\eta$ cannot be separated. Importantly, the theoretical non-identifiability at $\rho = 0$ is transmitted in practice in a relatively wide neighborhood around $\rho = 0$, which connects to the notion of near-redundancy \citep{catchpole2001near,cole2010determining}. A model is near-redundant whenever it is formally full rank but behaves in practice as a redundant model because it is close to a non-identifiable model (for a given parameter set or dataset). This is exactly what happens here, as the identifiable state-space AR(1) model for $\rho \neq 0$ but close to $0$ borrows the identifiability properties of the submodel for which $\rho=0$.
 
The parameter $\sigma^2_{\varepsilon}$ is also problematic when zero -- latent variables are then always zero for an initial condition at rest -- and can be investigated through PLUR decomposition in the MAR(1) model framework. Importantly, estimation becomes increasingly difficult in practice the closer one gets to these points in parameter space (or rather lines, in 3D; more generally, these are measure-zero subsets). Estimation issues also appear in adjacent regions of parameter space where identifiability is proven to be possible everywhere under the assumption of a steady state. Almost paradoxically, although the steady state is a required condition to prove the (non)identifiability of such stochastic processes, their parameters tend to be less easy to estimate (more bias, less precision) when the models are simulated at steady state. In Appendix \ref{LongSimulations}, longer time series ($T=500$) are used to improve estimates: we show that these estimation difficulties are lessened but still persist for these substantial time series. Another approach proposes bias corrections of the AR(1) model for short time series \citep{dou2026unravelling}, but as we have shown above, estimator variance and correlation between estimators are more important issues than bias.

% On the advantages of including a transient phase
When a transient phase is included in the time series used for parameter estimation, alongside values close to the steady state, we found that parameter estimators are centered around the true value and have a small standard deviation even in case where $\sigma^2_{\varepsilon}$ is simulated close to 0. This confirms the intuition of biologists \citep{cao2017HumanGut} or psychologists \citep{adolf2025improved} who use perturbations of the system dynamics to better estimate the parameters. However, correlation between process and observation error estimators persists for the AR(1) model even when all estimators are estimated without notable bias and with substantial precision. Also, we need to note that this correlation tends to reduce for the MAR(1) model (see additional graphs in Appendix \ref{AdditionalGraphs}) when all the species share the same measure and observation errors. We therefore confirm for univariate and multivariate AR(1) models that it is not possible to separate unambiguously process from observation error without repeated surveys at a given time \citep{dennis2010replicated}.

% Talk about the case study. How do you re-interpret the results based on what we learned from theory and simulation studies in the following paragraphs? 
In the case study, we fitted univariate and multivariate state-space autoregressive models to time series of population counts for two ungulates in the Central Italian Alps. The AR(1) model was used to study the dynamics of each species separately, while the MAR(1) model investigated the potential for competition between the two ungulates. To obtain confidence intervals, a parametric bootstrap was performed. Since non-zero initial conditions were estimated, the parameter estimation context was similar to that of Section \ref{SimuTransientAR1}. The parametric bootstrap showed that autocorrelation parameters were well estimated, which was confirmed by the small confidence intervals in Table \ref{RealDataAR1}. For the multivariate model, parameters $a_{ij}$ were estimated so that the two-dimensional dynamics are eventually stationary (i.e., the eigenvalues of matrix $\bm{A}$ are in the unit sphere), even if throughout most of the observed time series, the steady state had not been reached. The transient phase included in the time series helped to obtain, as for the univariate models, parameter estimates with small confidence intervals. This was also true for variance parameters, even if a compensation between estimates was observed (Figure \ref{VariancesCaseStudy}).
%How does that compare with what the authors found in the original paper (although they used slightly different models). 
In previous work on the same dataset \citet{colartti2019longterm} investigated the density dependence of both species population growth rates ($\rho \neq 1$). They rejected the null hypothesis of density independence of population growth rates (corresponding here to $\rho = 1$). In accordance with their findings, autoregressive parameters of the AR(1) are estimated a bit below one ($\rho=0.8902\,[0.8876, 0.8928]$ and $\rho=0.9255\,[0.9231, 0.9280]$ for respectively red deer and chamois), with CIs not including one. The multivariate model, with competition between species included,  estimated diagonal elements $a_{11}=0.8876\,[0.8860,0.8892]$ and $a_{22}=1.0003\,[0.9975,1.0031]$, meaning that in the multivariate model self-regulation of the red deer is established, while it is less obvious for the chamois. Regarding cross-species effects, in previous empirical studies \citep{bertolino2009foodniche, andreoli2016feeding, colartti2019longterm}, statistical analyses suggested a potential for competition by reporting reduction of chamois populations living on the Italian Alps in the presence of red deer. 
%between chamois and red deer may occur on the Italian Alps.
We are in agreement with this statement due to the estimation $a_{21}=-0.0611\,[-0.0626, -0.0595]$ giving the negative effect of the log-abundance of red deer on the population growth rate of chamois. As for previous studies, no reciprocal negative effect of chamois on red deer was detected. 

% some limitations and technical perspectives
Throughout this paper, the identifiability of univariate and two-dimensional multivariate autoregressive state-space models without covariates has been investigated. Although it makes sense to start with such models, we could have consider more complex ones. Let us first consider what would occur if we had more species/states. As noted by previous works on the identifiability of state-space models \citep{cole2010determining, cole2016parameter, barraquand2025identifiability}, when the symbolic differentiation approach (described in Section \ref{TheoreticalContext}) is performed using Maple or a similar software, it may run out of memory trying to calculate the rank of the derivative matrix of a complex exhaustive summary. A hybrid symbolic-numerical approach as outlined by \citet{cole2020parameter} consists by contrast in finding the derivative matrix symbolically but then calculating the rank numerically, for multiple random sets of parameter values. This will likely be a reasonable approach to use the exhaustive summary presented in Section \ref{TheoreticalContext} for more interacting species. Moreover, this exhaustive summary is built for a model without covariates. A natural extension to the present work may involve determining the theoretical (non-)identifiability of autoregressive SSMs by using an exhaustive summary derived from the Kalman filter \citep{barraquand2025identifiability}, which allows to include covariates. In addition, practical (non-)identifiability could be explored through a simulation study involving the covariates available in the ungulate dataset.

% Open on the bigger picture. 
% What could we say about other case studies, with potentially different parameters / data quantity from the one we studied here? -> actually we did not go that way and simply end on a 
% Conclusion
These limitations and natural extensions aside, our study has clearly shown that while state-space models typical of ecological modelling are identifiable almost everywhere, they are not identifiable when the autoregression parameter is zero, or for the multivariate model, when the process error variance is zero. These punctual theoretical identifiability issues then transform into larger practical parameter identifiability issues, in a neighborhood around the problematic points, which explains why previous simulation studies \citep{knape2008estimability,AugerMethe2016state} found difficulties estimating near these parameter values. Such results are connected to the notion of near-redundancy (a model close to the one being fitted is non-identifiable, \citealp{catchpole2001near,cole2010determining}). But these statements are true at the steady state, once the stationary regime is reached: we further show that having part of the time series that has not reached the steady state helps the estimation, confirming the intuition of many biologists and ecologists, although persistent correlation between process and observation variance can remain in absence of repeated observations. Many time series include such a transient phase, which is sometimes removed to work only in the stationary regime. Our findings suggest that keeping it may often be wiser, especially when the process error variance does not appear very high. 

%% We can explain to an editor that two intuitions of ecological statistics, partly based on simulation studies, are that rho = 0 or close makes estimation difficult (note that a population growth rate prop to -x_t is possible) and that having a transient phase can be useful. We show why the first one is true and that the second, which is largely ecological lore, is true as well, based on simulations. 

%% Target: Biometrics, JABES

\paragraph{Acknowledgements} This work was supported by grant ANR-20-CE45-0004. We are grateful to Vincent Couallier for encouraging us to explore problematic parameter values and F\'elix Roy for connecting us to the microbiology literature on fitting multispecies population models. 

\bibliographystyle{apalike}
\bibliography{mabiblio}

\section{Appendix}
\subsection{Additional graphs}
\label{AdditionalGraphs}

\begin{figure}[H]
    \centering
    \includegraphics[width=15cm]{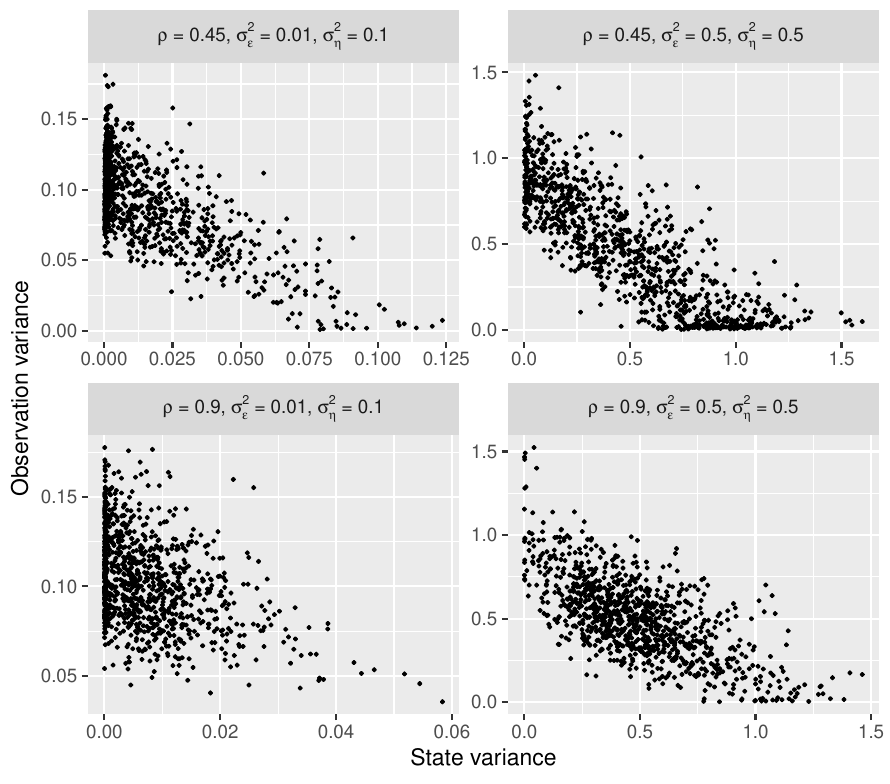}
    \caption{Correlation between the estimators and $x_0=5$}
    \label{fig2}
\end{figure}

\begin{figure}[H]
    \centering
    \includegraphics[width=15cm]{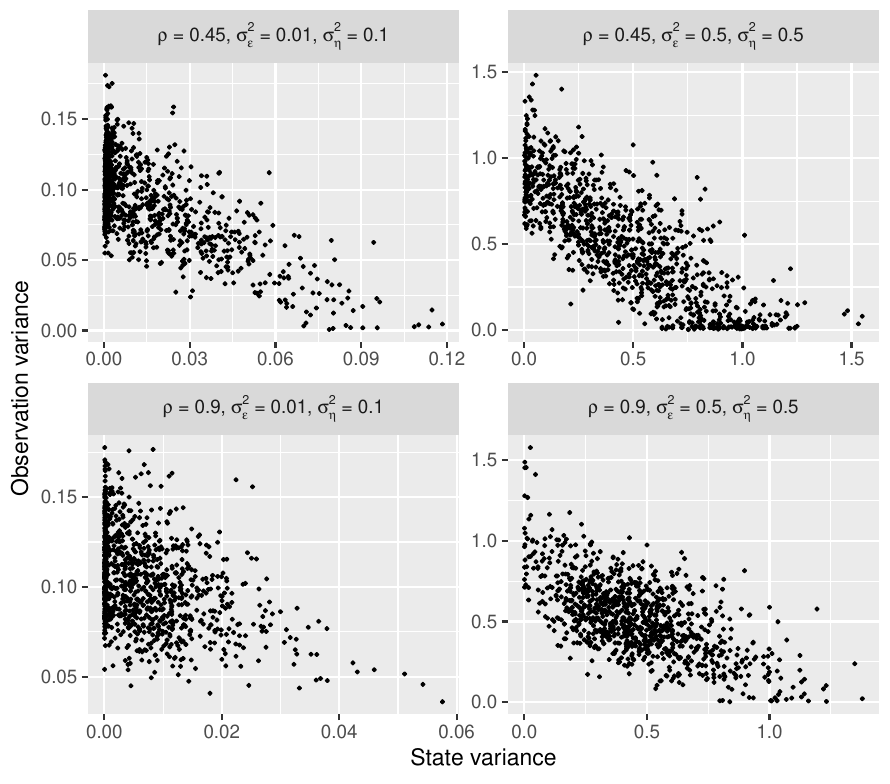}
    \caption{Correlation between the estimators and $x_0=10$}
    \label{fig3}
\end{figure}

\begin{figure}[H]
    \centering
    \includegraphics[width=15cm]{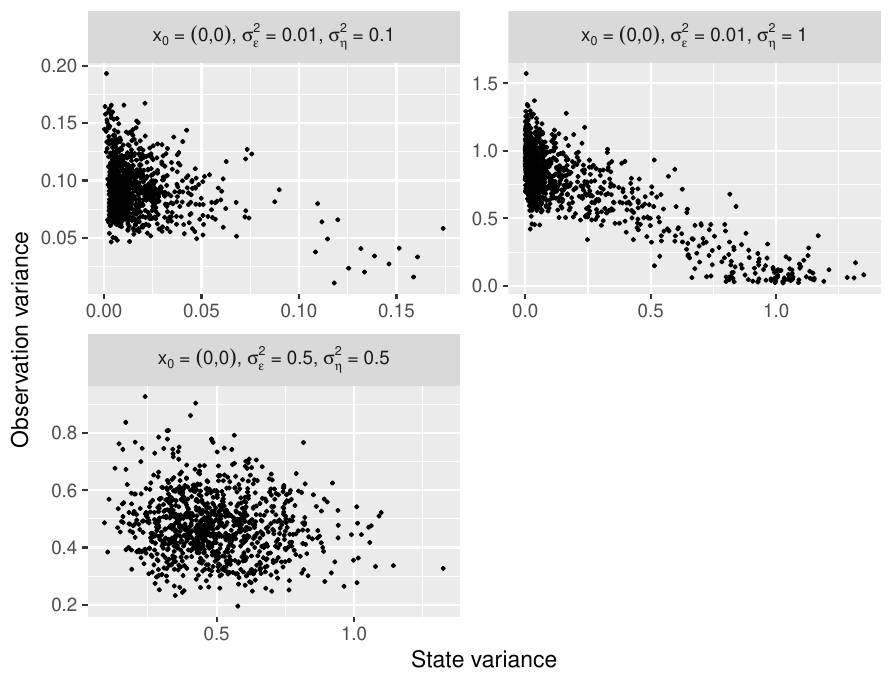}
    \caption{Correlation between the estimators for MAR(1) models and $\bm{x}_0=(0,0)$}
    \label{fig4}
\end{figure}

\begin{figure}[H]
    \centering
    \includegraphics[width=15cm]{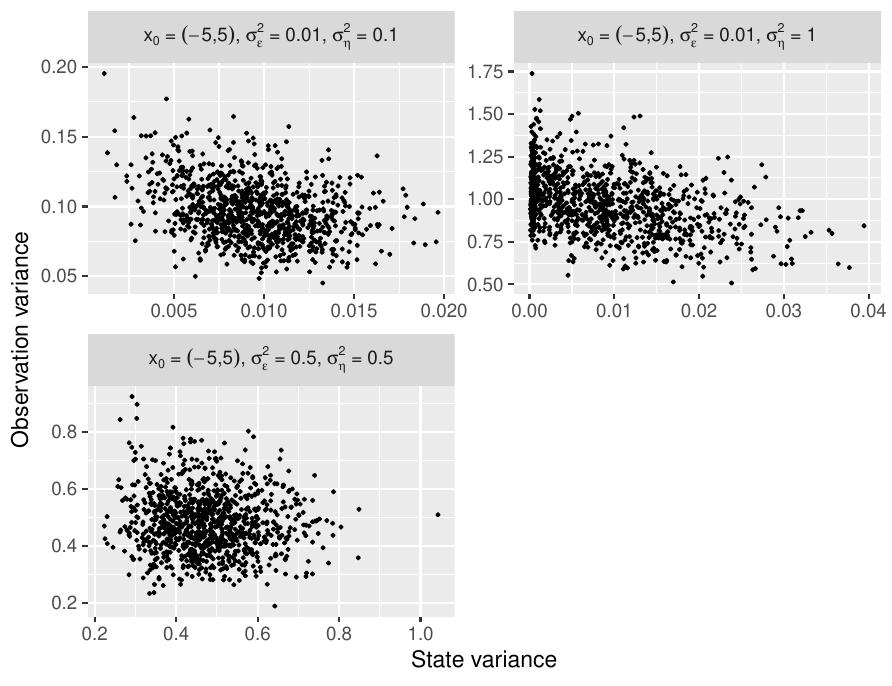}
    \caption{Correlation between the estimators for MAR(1) models and $\bm{x}_0=(-5,5)$}
    \label{fig5}
\end{figure}

\begin{figure}[H]
    \centering
    \includegraphics[width=15cm]{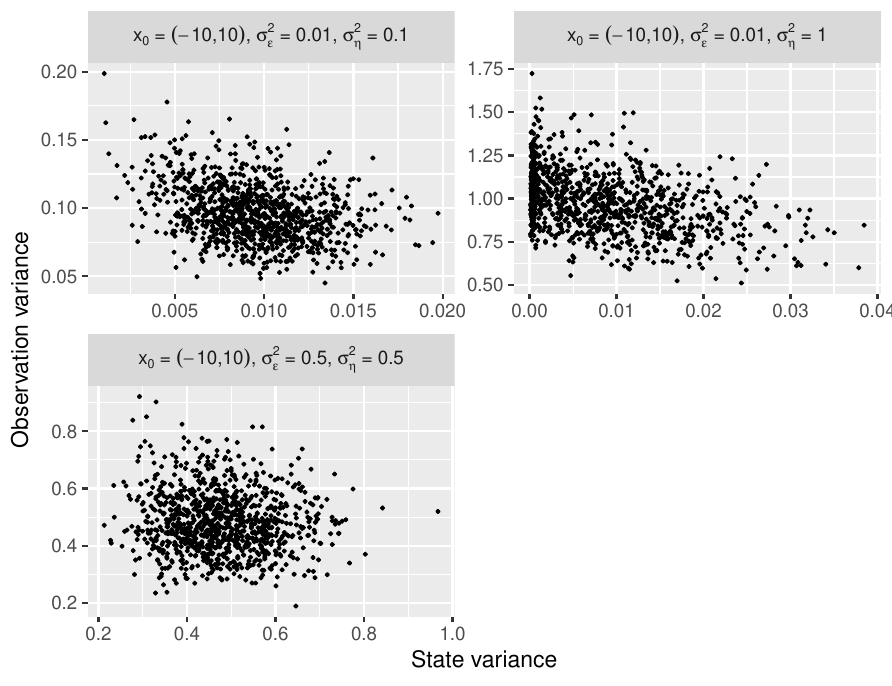}
    \caption{Correlation between the estimators for MAR(1) models and $\bm{x}_0=(-10,10)$}
    \label{fig6}
\end{figure}

\subsection{Simulations with longer time series}
\label{LongSimulations}

\begin{table}[H]
\caption{Mean values and standard deviations (in parentheses) over a thousand  repetitions, for $x_0=0$, $T=500$ and steady state. Each set of three lines is a single parameter set.}
\label{LongSimulation1}
\centering
    \begin{tabular}{|c|c|c|c|c|}
    \hline
                             & True & Estimated     & True & Estimated\\
    \hline
    $\rho$                   & 0    & 0.002 (0.188) & 0    & 0.009 (0.271) \\
    $\sigma^2_{\varepsilon}$ & 0.01 & 0.039 (0.012) & 0.5  & 0.226 (0.119) \\
    $\sigma^2_{\eta}$        & 0.1  & 0.070 (0.013) & 0.5  & 0.764 (0.128) \\
    \hline                         
    \hline
    $\rho$                   & 0.45 & 0.197 (0.230) & 0.45 & 0.454 (0.125)  \\
    $\sigma^2_{\varepsilon}$ & 0.01 & 0.036 (0.016) & 0.5  & 0.536 (0.227) \\
    $\sigma^2_{\eta}$        & 0.1  & 0.074 (0.016) & 0.5  & 0.463 (0.201) \\
    \hline
    \hline
    $\rho$                   & 0.7  & 0.572 (0.233) & 0.7  & 0.691 (0.066) \\
    $\sigma^2_{\varepsilon}$ & 0.01 & 0.021 (0.018) & 0.5  & 0.519 (0.140) \\
    $\sigma^2_{\eta}$        & 0.1  & 0.090 (0.018) & 0.5  & 0.484 (0.113) \\
    \hline
    \end{tabular}
\end{table}

\begin{table}[H]
\caption{Mean values and standard deviations in parenthesis over a thousand  repetitions, for $x_0\in\{5,10\}$, $T=500$ and transient phase.}
\label{LongSimulation2}
\centering
    \begin{tabular}{|c|c|c|c|c|c|}
    \hline
    &                         & True & Estimated     & True & Estimated\\                     
    \hline
    \multirow{6}{*}{$x_0=5$}
    &$\rho$                   & 0.45 & 0.448 (0.047) & 0.45 & 0.448 (0.100) \\
    &$\sigma^2_{\varepsilon}$ & 0.01 & 0.011 (0.008) & 0.5  & 0.529 (0.205) \\
    &$\sigma^2_{\eta}$        & 0.1  & 0.098 (0.011) & 0.5  & 0.470 (0.185) \\
    \cline{2-6}
    &$\rho$                   & 0.9  & 0.899 (0.010) & 0.9  & 0.896 (0.024) \\
    &$\sigma^2_{\varepsilon}$ & 0.01 & 0.010 (0.003) & 0.5  & 0.504 (0.090) \\
    &$\sigma^2_{\eta}$        & 0.1  & 0.100 (0.008) & 0.5  & 0.497 (0.074) \\
    \hline   
    \hline
    \multirow{6}{*}{$x_0=10$}
    &$\rho$                   & 0.45 & 0.449 (0.023) & 0.45 & 0.447 (0.070) \\
    &$\sigma^2_{\varepsilon}$ & 0.01 & 0.011 (0.007) & 0.5  & 0.515 (0.171) \\
    &$\sigma^2_{\eta}$        & 0.1  & 0.099 (0.011) & 0.5  & 0.484 (0.158) \\
    \cline{2-6}
    &$\rho$                   & 0.9  & 0.900 (0.005) & 0.9  & 0.897 (0.020) \\
    &$\sigma^2_{\varepsilon}$ & 0.01 & 0.010 (0.003) & 0.5  & 0.501 (0.086) \\
    &$\sigma^2_{\eta}$        & 0.1  & 0.100 (0.008) & 0.5  & 0.499 (0.073) \\
    \hline   
    \end{tabular}
\end{table}

\begin{table}[H]
\caption{Mean values and standard deviations in parenthesis over a thousand repetitions for $\bm{x}_0\in\{(0,0); (-5,5); (-10,10)\}$ and $T=500$.}
\label{LongSimulation3}
\centering
    \begin{tabular}{|c|c|c|c|c|c|c|c|}
    \hline
    &                         & True & Estimated     & True & Estimated       & True & Estimated\\                     
    \hline
    \multirow{6}{*}{$\bm{x}_0=\begin{pmatrix}
        0\\
        0
    \end{pmatrix}$}
    &$a_{11}$                 & -1.5 & -1.461 (0.231) & -1.5 & -0.230 (0.465) & -1.5 & -1.505 (0.090)\\
    &$a_{12}$                 & 0.7  & 0.694 (0.115)  & 0.7  & 0.322 (0.219)  & 0.7  & 0.703 (0.041)\\
    &$a_{21}$                 & -4   & -3.870 (0.607) & -4   & -0.453 (0.931) & -4   & -4.009 (0.221)\\
    &$a_{22}$                 & 2    & 1.963 (0.215)  & 2    & 0.908 (0.283)  & 2    & 2.003 (0.078)\\
    &$\sigma^2_{\varepsilon}$ & 0.01 & 0.011 (0.003)  & 0.01 & 0.097 (0.074)  & 0.5  & 0.498 (0.057)\\
    &$\sigma^2_{\eta}$        & 0.1  & 0.100 (0.006)  & 1    & 0.956 (0.079)  & 0.5  & 0.499 (0.033)\\
    \hline
    \hline
    \multirow{6}{*}{$\bm{x}_0=\begin{pmatrix}
        -5\\
        5
    \end{pmatrix}$}
    &$a_{11}$                 & -1.5 & -1.502 (0.031) & -1.5 & -1.595 (0.088) & -1.5 & -1.503 (0.062)\\
    &$a_{12}$                 & 0.7  & 0.703 (0.024)  & 0.7  & 0.846 (0.079)  & 0.7  & 0.703 (0.031)\\
    &$a_{21}$                 & -4   & -3.996 (0.062) & -4   & -3.757 (0.167) & -4   & -4.001 (0.127)\\
    &$a_{22}$                 & 2    & 2.002 (0.024)  & 2    & 2.106 (0.073)  & 2    & 2.001 (0.045)\\
    &$\sigma^2_{\varepsilon}$ & 0.01 & 0.010 (0.001)  & 0.01 & 0.010 (0.003)  & 0.5  & 0.497 (0.044)\\
    &$\sigma^2_{\eta}$        & 0.1  & 0.100 (0.006)  & 1    & 1.005 (0.056)  & 0.5  & 0.500 (0.033)\\
    \hline
    \hline
    \multirow{6}{*}{$\bm{x}_0=\begin{pmatrix}
        -10\\
        10
    \end{pmatrix}$}
    &$a_{11}$                 & -1.5 & -1.502 (0.016) & -1.5 & -1.565 (0.045) & -1.5 & -1.502 (0.044)\\
    &$a_{12}$                 & 0.7  &  0.701 (0.012) & 0.7  & 0.793 (0.040)  & 0.7  & 0.702 (0.023)\\
    &$a_{21}$                 & -4   & -3.998 (0.031) & -4   & -3.844 (0.089) & -4   & -4.000 (0.076)\\
    &$a_{22}$                 & 2    & 2.001 (0.012)  & 2    & 2.072 (0.037)  & 2    & 2.001 (0.027)\\
    &$\sigma^2_{\varepsilon}$ & 0.01 & 0.010 (0.001)  & 0.01 & 0.010 (0.003)  & 0.5  & 0.497 (0.038)\\
    &$\sigma^2_{\eta}$        & 0.1  & 0.100 (0.006)  & 1    & 1.008 (0.057) & 0.5  & 0.500 (0.033)\\
    \hline
    \end{tabular}
\end{table}

\subsection{PLUR decomposition}
\label{PLURdecompositionMAR1}

The derivative matrix of Section \ref{SectionMAR1} is decomposed through the matrices $\bm{P}$, $\bm{L}$, $\bm{U}$ and $\bm{R}$ detailed in this appendix.

The matrix $\bm{P}$ writes
\begin{equation*}
    \bm{P}=\begin{pmatrix}
        1 & 0 & 0 & 0 & 0 & 0 
\\
 0 & 1 & 0 & 0 & 0 & 0 
\\
 0 & 0 & 1 & 0 & 0 & 0 
\\
 0 & 0 & 0 & 0 & 1 & 0 
\\
 0 & 0 & 0 & 1 & 0 & 0 
\\
 0 & 0 & 0 & 0 & 0 & 1

    \end{pmatrix}
\end{equation*}

The matrix $\bm{L}$ writes 
\begin{equation*}
    \bm{L}=\begin{pmatrix}
        1 & 0 & 0 & 0 & 0 & 0\\
        -\frac{a_{21}}{a_{22}} & 1 & 0 & 0 & 0 & 0\\
         -\frac{a_{12}}{a_{22}} & \frac{a_{12}}{a_{21}} & 1 & 0 & 0 & 0\\
         L_{41} & L_{42} & L_{43} & 1 & 0 & 0\\
         \frac{a_{11}}{a_{22}} & L_{52} & L_{53} &  0 & 1 & 0\\
         0 & L_{62} & L_{63} & 0 & \frac{a_{22}}{\sigma^2_{\varepsilon}} & 1
    \end{pmatrix}
\end{equation*}
where
\begin{equation*}
    L_{41}=\frac{a_{11} a_{22}-a_{12} a_{21}}{a_{22} \sigma^2_{\eta}},
\end{equation*}
\vspace{0.5 cm}
\begin{equation*}
    L_{42}=\frac{-a_{12}^{2} a_{21}^{2}+a_{12} (2 a_{11} a_{22}+1) a_{21}+(-a_{11}^{2}+1) a_{22}^{2}}{a_{21} (a_{11} a_{22}-a_{12} a_{21}+1) \sigma^2_{\eta}},
\end{equation*}
\vspace{0.5 cm}
\begin{equation*}
    L_{43}=\frac{
    \begin{aligned}
        &-a_{12}^{3} a_{21}^{4} \sigma^2_{\eta}+3 \sigma^2_{\eta} a_{12}^{2} (a_{11} a_{22}+\frac{1}{3}) a_{21}^{3}\\
        &-3 a_{12} (((a_{11}^{2}-\frac{1}{3}) a_{22}^{2}-\frac{a_{11}^{2}}{3}-\frac{1}{3}) \sigma^2_{\eta}+\frac{2 a_{12}^{2} \sigma^2_{\varepsilon}}{3}) a_{21}^{2}\\
        &+((a_{22}-1) (a_{22}+1) (a_{11}-1) (a_{11}+1) (a_{11} a_{22}-1) \sigma^2_{\eta}+4 (a_{11} a_{22}+\frac{1}{2}) a_{12}^{2} \sigma^2_{\varepsilon}) a_{21}\\
        &-2 a_{22}^{2} a_{12} \sigma^2_{\varepsilon} (a_{11}-1) (a_{11}+1)
    \end{aligned}
    }
    {2 \sigma^2_{\eta} (a_{11} a_{22}-a_{12} a_{21}+1) a_{12}^{2} \sigma^2_{\varepsilon}},
\end{equation*}
\vspace{0.5 cm}
\begin{equation*}
    L_{52}=\frac{-(a_{11}-a_{22}) (a_{11} a_{22}-a_{12} a_{21}+1) \sigma^2_{\eta}+a_{22} \sigma^2_{\varepsilon}}{a_{21} (a_{11} a_{22}-a_{12} a_{21}+1) \sigma^2_{\eta}},
\end{equation*}
\vspace{0.5 cm}
\begin{equation*}
    L_{53}=\frac{
    \begin{aligned}
        &(a_{21} (a_{11}-a_{22}) a_{12}^{2}+(a_{11} a_{22}^{2}+(-a_{11}^{2}+a_{21}^{2}+1) a_{22}-a_{11}) a_{12})\sigma^2_{\eta}\\
        &+(-a_{11} a_{21} a_{22}^{2}+a_{11} a_{21}) \sigma^2_{\eta}+a_{12} a_{22} \sigma^2_{\varepsilon}
    \end{aligned}
    }
    {\sigma^2_{\eta} (a_{11} a_{22}-a_{12} a_{21}+1) a_{12}^{2}},
\end{equation*}
\vspace{0.5 cm}
\begin{equation*}
    L_{62}=\frac{a_{22}^{2}}{a_{21} \sigma^2_{\eta} (a_{11} a_{22}-a_{12} a_{21}+1)},
\end{equation*}
\vspace{0.5 cm}
\begin{equation*}
    L_{63}=\frac{
    \begin{aligned}
        &-a_{21} ((-a_{12}^{3}-a_{12} a_{22}^{2}-a_{12}) a_{21}+(a_{11} a_{22}+1) a_{12}^{2}+a_{11} a_{22}^{3}-a_{11} a_{22}-a_{22}^{2}+1) \sigma^2_{\eta}\\
        &+2 a_{12} a_{22}^{2} \sigma^2_{\varepsilon}
    \end{aligned}
    }
    {2 \sigma^2_{\eta} (a_{11} a_{22}-a_{12} a_{21}+1) a_{12}^{2} \sigma^2_{\varepsilon}}.
\end{equation*}
\vspace{1cm}
The matrix $\bm{U}$ writes
\begin{equation*}
    \bm{U}=\begin{pmatrix}
        a_{22} \sigma^2_{\eta} & U_{12} & U_{13} & a_{22} & U_{15} & 0 
\\
 0 & U_{22} & U_{23} & 0 & U_{25} & \sigma^2_{\varepsilon} 
\\
 0 & 0 & -\frac{2 a_{12}^{2} \sigma^2_{\varepsilon}}{a_{21}} & 0 & 0 & -\frac{a_{12} \sigma^2_{\varepsilon}}{a_{21}} 
\\
 0 & 0 & 0 & U_{44} & U_{45} & U_{46}
\\
 0 & 0 & 0 & 0 & \frac{\sigma^2_{\varepsilon}}{\sigma^2_{\eta}} & U_{56}
\\
 0 & 0 & 0 & 0 & 0 & U_{66}

    \end{pmatrix}
\end{equation*}
where
\begin{equation*}
    U_{12}=-\sigma^2_{\eta} (2 a_{11} a_{22}-a_{12} a_{21}+a_{22}^{2}+1),
\end{equation*}
\vspace{0.5 cm}
\begin{equation*}
    U_{13}=2 \sigma^2_{\eta} (a_{11} a_{22}^{2}-a_{12} a_{21} a_{22}+a_{11}+a_{22}),
\end{equation*}
\vspace{0.5 cm}
\begin{equation*}
    U_{15}=-2 a_{11} a_{22}+a_{12} a_{21}-a_{22}^{2}-1,
\end{equation*}
\vspace{0.5 cm}
\begin{equation*}
    U_{22}=-\frac{a_{21} \sigma^2_{\eta} (a_{11} a_{22}-a_{12} a_{21}+1)}{a_{22}},
\end{equation*}
\vspace{0.5 cm}
\begin{equation*}
    U_{23}=\frac{2 \sigma^2_{\eta} (a_{11}+a_{22}) a_{21}+2 a_{12} a_{22} \sigma^2_{\varepsilon}}{a_{22}},
\end{equation*}
\vspace{0.5 cm}
\begin{equation*}
    U_{25}=-\frac{a_{21} (a_{11} a_{22}-a_{12} a_{21}+1)}{a_{22}},
\end{equation*}
\vspace{0.5 cm}
\begin{equation*}
   U_{44}= \frac{-a_{11} a_{22}+a_{12} a_{21}}{\sigma^2_{\eta}},
\end{equation*}
\vspace{0.5 cm}
\begin{equation*}
    U_{45}=\frac{(a_{11}+a_{22}) (a_{11} a_{22}-a_{12} a_{21}+1)}{\sigma^2_{\eta}},
\end{equation*}
\vspace{0.5 cm}
{\small
\begin{equation*}
    U_{46}=\frac{((a_{22}-1) a_{11}-a_{12} a_{21}-a_{22}+1) (a_{11} a_{22}-a_{12} a_{21}-1) ((a_{22}+1) a_{11}-a_{12} a_{21}+a_{22}+1)}{2 a_{12} (a_{11} a_{22}-a_{12} a_{21}+1)} ,
\end{equation*}
}
\vspace{0.5 cm}
\begin{equation*}
    U_{56}=-\frac{\sigma^2_{\varepsilon} (a_{11} a_{22}^{2}-a_{12} a_{21} a_{22}-a_{11})}{a_{12} (a_{11} a_{22}-a_{12} a_{21}+1)}.
\end{equation*}
\vspace{0.5 cm}
\begin{equation*}
   U_{66}= \frac{a_{12}^{2}+a_{22}^{2}-1}{2 a_{12}}
\end{equation*}
We omit matrix $\mathbf{R}$ which has more complicated form for simplicity and refer the reader to the Maple code. 

\end{document}